\documentclass[sigconf,natbib=true,nonacm=true]{acmart}
\usepackage{siunitx}
\usepackage{colortbl}
\usepackage{array}

\usepackage{algorithm}
\usepackage{tabularx}
\usepackage{longtable}
\usepackage{ragged2e}
\usepackage{needspace}

\AtBeginDocument{\raggedbottom}

\author{Jingyuan Zheng}
\affiliation{\institution{Hangzhou Dianzi University}\city{Hangzhou}\country{China}}
\email{zhengjoy@hdu.edu.cn}
\author{Dongjing Wang}
\authornote{Corresponding author.}
\affiliation{\institution{Hangzhou Dianzi University}\city{Hangzhou}\country{China}}
\email{dongjing.wang@hdu.edu.cn}
\author{Xin Zhang}
\affiliation{\institution{Hangzhou Dianzi University}\city{Hangzhou}\country{China}}
\email{zhangxin@hdu.edu.cn}
\author{Haoxuan Li}
\affiliation{\institution{Hangzhou Dianzi University}\city{Hangzhou}\country{China}}
\email{lihaoxuan@hdu.edu.cn}
\author{Kai Wang}
\affiliation{\institution{Hangzhou Dianzi University}\city{Hangzhou}\country{China}}
\email{wangk@hdu.edu.cn}
\author{Hao Chen}
\affiliation{\institution{Hangzhou Dianzi University}\city{Hangzhou}\country{China}}
\email{haoc@hdu.edu.cn}
\author{Shuhong Shen}
\affiliation{\institution{Hangzhou Dianzi University}\city{Hangzhou}\country{China}}
\email{shenshuhong@hdu.edu.cn}
\author{Yuxin Zhou}
\affiliation{\institution{Hangzhou Dianzi University}\city{Hangzhou}\country{China}}
\email{yuxin_zhou@hdu.edu.cn}
\author{Yuxiang Wang}
\affiliation{\institution{Hangzhou Dianzi University}\city{Hangzhou}\country{China}}
\email{lsswyx@hdu.edu.cn}
\author{Xudong Shen}
\affiliation{\institution{Fuxi AI Lab, NetEase Games, NetEase Inc.}\city{Hangzhou}\country{China}}
\email{hzshenxudong@corp.netease.com}
\author{Haiping Zhang}
\affiliation{\institution{Hangzhou Dianzi University}\city{Hangzhou}\country{China}}
\email{zhanghp@hdu.edu.cn}
\author{Butian Huang}
\affiliation{\institution{Hangzhou Dianzi University}\city{Hangzhou}\country{China}}
\email{butian@hdu.edu.cn}
\author{Dongjin Yu}
\affiliation{\institution{Hangzhou Dianzi University}\city{Hangzhou}\country{China}}
\email{yudj@hdu.edu.cn}
\setcopyright{none}
\acmDOI{}
\acmISBN{}
\acmConference{}{}{}
\acmYear{}
\copyrightyear{}
\date{}
\renewcommand{\shortauthors}{Jingyuan Zheng et al.}

\begin{document}
\title[QoSkill]{QoSkill: Unifying Skill Selection and Execution for QoS-Aware LLM Agents}
\begin{abstract}
Completing complex tasks with large language model (LLM) agents requires turning reusable capabilities into reliable results with efficient resource use. Skills encapsulate specialized knowledge and workflows. Their delivery quality and resource consumption depend not only on functional relevance, but also on suitability for current requirements and how they are used during execution. Existing retrieval and autonomous execution methods enable agents to discover and use relevant Skills. However, pre-selection assessments of applicability and cost need to remain linked to subsequent actions to avoid incorrect deliverables and repeated work caused by overlooked usage guidance. We propose QoSkill, a quality-of-service (QoS)-aware agent architecture that connects Skill selection and execution through updatable use bindings. When selecting Skills, QoSkill jointly considers task requirements, usage conditions, and reading costs. During execution, it checks actions against previously read guidance and uses updated evidence to guide adjustments in Skill use and reuse of completed work. We compare QoSkill with retrieval methods, methods that optimize Skill selection and use, and full agent systems across 99 scenarios with a shared library of 111 Skills. All methods execute tasks autonomously, and we assess applicability across four execution models. In the main comparison using GPT-6-Luna, QoSkill ties for the highest number of qualified deliveries at 80, eight more than OpenHands. Including failed-run overheads, it reduces token consumption and time per qualified delivery by approximately 25\% and 53\%, respectively. These results show that consistently using selection and usage evidence in execution decisions enables more qualified deliveries at lower resource cost per qualified delivery.

\end{abstract}

\maketitle
\section{Introduction}
\label{sec:introduction}
For large language model (LLM) agents to complete complex tasks reliably and efficiently, available capabilities must be translated into effective execution \cite{agentbench,react}. Skills encapsulate specialized knowledge, workflows, and tool resources, enabling agents to reuse external capabilities \cite{agentskills}. Yet access to a capability does not guarantee quality or efficiency. Functionally relevant Skills can differ in their applicability conditions and execution costs, while different ways of using the same Skill can change both final results and resource consumption \cite{usage,align}. Ignoring specific task requirements during selection or failing to apply available usage guidance during execution can prevent agents from fully exploiting these capabilities. Skill-based agents therefore need to incorporate quality of service (QoS) into both capability selection and use, improving task completion quality while accounting for time and model token consumption. We investigate how task requirements, the basis for Skill selection and use, and execution feedback can jointly inform this process so that capability reuse consistently contributes to high-quality, efficient task completion.

Existing research supports Skill discovery and use in several ways. Retrieval and ranking methods \cite{bm25,qwen,rank} identify relevant candidates. Cost-aware selection \cite{bfr}, two-stage Skill retrieval \cite{seek}, and refinement through trial execution \cite{usage} further improve Skill selection and use, while full agent frameworks such as OpenHands \cite{sdk} allow models to invoke tools and advance tasks based on feedback. These approaches strengthen candidate discovery, selection and use, and autonomous execution. We examine how these capabilities can jointly support ongoing QoS decisions within a task. Initial selection requires interpreting candidate usage conditions and the cost of the work they entail in light of current requirements. Subsequent execution must draw on this information to assess actual Skill use and adjust the next step as new observations arrive. The key is therefore to maintain an updatable link between the basis for selection, actual operations, and current evidence, allowing information obtained during selection and use to continue improving execution quality and resource efficiency.

Maintaining this connection involves two interrelated challenges. The agent must assess suitability before selection and put that assessment into practice during execution. During selection, Skills with similar functions can entail different processing paths. Task requirements determine which operations are necessary and which work can be avoided. For example, several Skills may support workbook processing, but preserving formulas, updating calculated values, and delivering a file that supports further calculation impose different requirements on editing and recalculation. During execution, reading applicability guidance does not guarantee that the model will follow its key conditions, and completed checks may no longer apply to updated artifacts. Recalculation alone cannot supply missing edits, nor can checks performed before a file is modified directly validate the modified deliverable. QoS optimization therefore needs to carry pre-loading assessments of suitability and work costs into runtime usage checks and evidence updates, enabling agents to continue or adjust Skill use based on currently valid information.

\begin{figure*}[!t]
\centering
\includegraphics[width=0.90\textwidth]{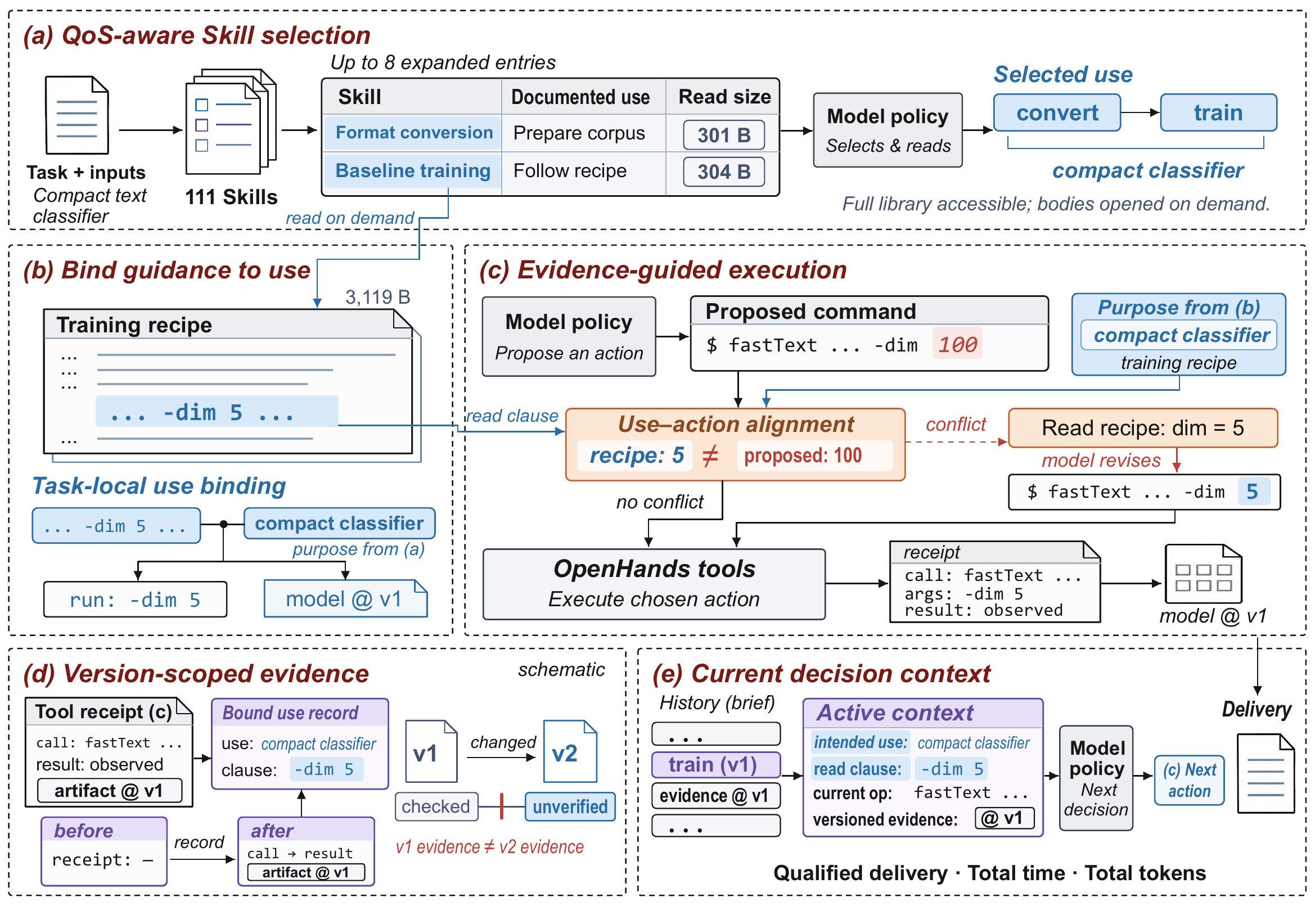}
\caption{Overview of QoSkill. Initial selection combines task purpose, public usage conditions, and reading costs. Task-local use bindings connect previously read clauses, actual operations, tool receipts, and artifact versions so that currently valid evidence continues to inform subsequent decisions. The classifier example shows how -dim 5 in a previously read recipe is used to check a proposed -dim 100 command, which the model then revises.}
\Description{Five connected panels show Skill selection, use binding, action alignment, version-scoped evidence and the current decision context.}
\label{fig:architecture}
\end{figure*}

Our central insight is to connect Skill selection and execution through updatable use bindings, retaining the rationale for Skill use as a basis for subsequent decisions. Following this insight, we propose QoSkill, which brings task requirements, Skill usage conditions, and execution feedback into a unified QoS decision loop (Figure~\ref{fig:architecture}). Before loading, QoSkill relates current requirements to candidate usage conditions and reading costs and checks the proposed selection against explicit capability evidence, jointly considering applicability and resources. After a Skill is successfully loaded, a use binding associates the clauses read from the Skill and their intended purpose with actual operations. Tool receipts provide execution evidence, while changes to artifact versions update the scope in which that evidence remains valid. The coordinator uses this information to check the current action and provide feedback as needed on deviations in use, reusable work, or conflicts with delivery requirements. This feedback supports action revision, work reuse, or completion of the deliverable. The current context presents relevant evidence and retains access to the original text to limit repeated reading. Through this loop, QoSkill considers intended use at initial selection and uses execution feedback to update the basis for subsequent use, jointly improving task completion quality and resource efficiency.

Across 99 scenarios derived from 33 parent tasks and a shared library of 111 Skills, QoSkill increases qualified deliveries and improves resource efficiency. Each method selects and uses Skills autonomously. Final artifacts are evaluated against independent task-specific acceptance criteria, with all online preparation, selection, execution, and checking costs included. With the same GPT-6-Luna execution model, QoSkill ties for the highest number of qualified deliveries at 80/99, compared with 72/99 for OpenHands. Token consumption and time per qualified delivery decrease by approximately 25\% and 53\%, respectively, including the costs of failed runs. QoSkill also uses fewer online resources than Skill-Usage, which achieves the same 80/99 qualified deliveries. A factorial ablation shows that both information provided for initial Skill selection and guidance during execution increase qualified deliveries. Comparisons across four execution models further show that QoSkill matches or exceeds OpenHands in qualified deliveries while reducing typical token consumption on scenarios where both methods deliver qualified results.

Our contributions are threefold.

\begin{itemize}
\item \textbf{Use-aware QoS Skill selection.} We relate current requirements to publicly available usage conditions, capability evidence, and reading costs for candidate Skills. Before the first load, we identify suitable ways to use the candidates and check the proposed selection, accounting for both task applicability and subsequent work requirements.

\item \textbf{An execution loop driven by use bindings.} Task-local use bindings associate the clauses read, actual operations, and execution evidence. Evidence applicability is updated with object versions, enabling the agent to continue using currently valid evidence or receive targeted feedback. This keeps the basis for selection active throughout execution.

\item \textbf{End-to-end evaluation of actual deliverables.} We evaluate QoSkill under autonomous Skill selection and use from a shared library, independent task-specific acceptance checks, and resource accounting over the full process. The evaluation demonstrates improvements in qualified deliveries and resource efficiency per qualified delivery. A factorial ablation identifies the roles of initial selection information and runtime guidance, while cross-model comparisons and repeated runs assess the applicability and stability of the gains.

\end{itemize}

\section{Related Work}
\label{sec:related}
\subsection{Skill Retrieval, Adaptation and Composition}
\label{sec:related-skills}
Discovering and invoking reusable capabilities underpins Skill selection and use. Toolformer \cite{toolformer} learns when to call APIs and how to use their responses. Gorilla \cite{gorilla} combines document retrieval with API call generation, while ToolLLM \cite{toolllm} jointly addresses retrieval, planning, and invocation over large API libraries. Skill libraries extend reuse to executable programs and procedural knowledge. Voyager \cite{voyager} accumulates code skills in Minecraft and refines programs using environmental feedback. For Skills packaged as documents and resources, BM25 \cite{bm25}, Qwen3 Embedding \cite{qwen}, and Rank-R1 \cite{rank} provide foundations for lexical matching, semantic representation, and reasoning-based reranking, respectively. SkillSeek \cite{seek} integrates bi-encoder retrieval and cross-encoder reranking into an agent query interface to study how two-stage Skill retrieval affects downstream task utility.

Once candidates have been discovered, optimization of Skill selection and use primarily focuses on content presentation, task adaptation, and resource composition. SkillAlign \cite{align} organizes Skills as multi-view procedural cards and examines how interfaces presenting full instructions, hints, compressed summaries, or workflows affect task success and context overhead. Skill-Usage \cite{usage} studies Skill use under autonomous selection and retrieval, improving adaptation through task-specific and task-agnostic refinement. AgentComposition \cite{composition} extends optimization to combinations of execution models, tools, and Skills, using evaluations of these combinations and available execution feedback to improve configuration ranking. QoSkill focuses on maintaining the link between selection and usage evidence and actual Skill use. Intended use and publicly available usage conditions inform initial selection and subsequently provide the basis for checking operations.

\subsection{Feedback-Driven Agent Execution and Memory}
\label{sec:related-feedback}
Feedback-driven agents use environmental observations to revise their actions, with both execution interfaces and feedback organization shaping subsequent decisions. ReAct \cite{react} alternates reasoning and action to incorporate environmental observations into plan updates for the current task. SWE-agent \cite{sweagent} designs an agent-computer interface for browsing, editing, and testing code, while OpenHands SDK \cite{sdk} provides sessions, tool execution, and state management. For feedback utilization, Self-Refine \cite{selfrefine} uses the same model to generate feedback and iteratively revise outputs. Reflexion \cite{reflexion} converts task feedback into verbal reflections and uses episodic memory to guide subsequent attempts. HG-MCTS \cite{hgmcts} addresses information gathering for the current task, organizing progress with adaptive checklists and knowledge memory and guiding search through progress rewards and feedback.

Sustained use of execution information requires considering experience reuse, context overhead, and evidence applicability together. Agent Workflow Memory \cite{awm} extracts reusable workflows from experience to guide subsequent actions. MemGPT \cite{memgpt} manages information across memory tiers to support interactions and document processing beyond the context window. LLMLingua \cite{llmlingua} shortens prompts through budget allocation and token-level compression. QoSkill focuses on relating evidence to current Skill use. It binds the clauses read to specific purposes and maintains the scope in which execution observations remain valid according to object versions. The current context retains relevant evidence accordingly to support runtime usage checks and reuse of completed work.

\subsection{QoS-Aware Selection and Runtime Optimization}
\label{sec:related-qos}
QoS research distinguishes functionally feasible alternatives by their quality and resource attributes and uses runtime adaptation to address changing service conditions. Zeng et al. \cite{zengqos} combine QoS attributes, composition structures, and user constraints to study local selection and global allocation of Web services. Alrifai and Risse \cite{globalqos} further combine global optimization with local selection to improve the efficiency of large-scale service composition. MOSES \cite{moses} integrates runtime adaptation mechanisms to respond to environmental changes and users' QoS requirements. For LLM invocations, FrugalGPT \cite{frugalgpt} balances quality and cost through adaptive selection and cascades, while RouteLLM \cite{routellm} learns from preference data to route requests between stronger and weaker models. These studies incorporate quality-resource trade-offs into service composition, runtime adaptation, and model invocation, providing a foundation for QoS optimization of reusable capabilities.

QoS differences between Skills also depend on how usage conditions translate into actual work. Beyond Functional Relevance \cite{bfr} organizes functionally feasible Skills into execution routes and compares route costs during selection, accounting for the work required to complete the task when evaluating candidates. QoSkill optimizes the full execution process from Skill selection to final delivery. Task-local use bindings connect usage conditions, actual operations, and currently valid evidence, unifying pre-selection assessments of applicability and reading costs with runtime coordination of Skill use. Quality and resource considerations thus inform both Skill selection and actual use, and benefits are evaluated through final qualified deliveries and the time and tokens consumed throughout the process.

\section{QoSkill}
\label{sec:method}
QoSkill incorporates the current intended use and publicly available usage evidence into Skill selection. Task-local use bindings allow this evidence to continue informing execution. At selection time, functionality, usage conditions, and reading costs are presented together. During execution, previously read guidance is linked to actual operations and artifact versions, allowing current evidence to inform feedback on usage deviations or reusable work. By connecting initial selection with subsequent use, this design applies QoS optimization to route applicability, deviations in execution, and redundant work.

\subsection{Problem Formulation}
\label{sec:formulation}
Given a user request $x$, a set of input files $F$, and a shared Skill library $\mathcal{S}$, an agent produces a deliverable $A$ by reading Skills, invoking tools, and processing feedback. Each Skill contains a functional description, usage instructions, and optional resources such as source documents and scripts \cite{agentskills}. Different Skills or usage patterns can provide the same functionality, but their applicability conditions, output representations, and preparation requirements may differ. The agent must therefore jointly decide which Skills to use, which content to load, and how to apply it to the current inputs and delivery requirements.

Let $H_t$ denote the execution history at step t, $a_t$ the action proposed by the model, and $o_t$ the observation produced by execution. Actions include retrieving or loading Skills, reading inputs, running programs, inspecting artifacts, and submitting results. Observations include tool outputs, exit statuses, and changes to accessible files. We characterize service quality by whether the final deliverable passes task-specific acceptance checks, together with the time and model tokens required to produce it, as defined by

\begin{equation}
Q(\tau)=\bigl(Y(A),T(\tau),N(\tau)\bigr),\qquad Y(A)\in\{0,1\}.
\label{eq:qos}
\end{equation}
where $\tau$ is the complete execution trajectory, and $T$ and $N$ include all overhead from online preparation, selection, execution, and checking. Our objective is to improve both the qualified delivery rate and resource efficiency. To this end, QoSkill reduces unnecessary work along routes suited to the current purpose and provides evidence for adjusting usage that may produce incorrect deliverables. After a task finishes naturally, independent task-specific acceptance checks determine $Y$, and time and tokens are evaluated together. Runtime decisions use the public request, Skill content, and actual tool observations.

\subsection{Overview}
\label{sec:overview}
QoSkill connects selection, execution, and feedback through task-local use state, allowing the evidence established during selection to be checked against subsequent operations. As shown in Figure~\ref{fig:architecture}, successful loading creates a use binding. Before dispatching an operation, the coordinator queries the bindings and evidence relevant to that action and decides whether to proceed or return targeted feedback. After the operation returns, actual receipts and object changes update the state. The execution model then adjusts Skills, commands, or remaining work accordingly, forming a decision loop that spans the delivery process.

The execution model and state coordination components jointly implement this loop. The model interprets requests, proposes Skills and operations, and generates the next action based on feedback. The program checks explicit capability statements, links actual operations, and maintains the scope of evidence applicability. QoSkill reuses the model invocation, tool execution, and session management capabilities of OpenHands SDK \cite{sdk}, integrating coordination at loading, dispatch, and return. The task-local state and its update are represented as

\begin{equation}
z_t=(B_t,E_t,V_t),\qquad z_{t+1}=\operatorname{Update}(z_t,a_t,o_t).
\label{eq:state}
\end{equation}
where $B_t$ stores use bindings and work associations, $E_t$ stores execution and checking evidence, and $V_t$ stores the versions of tracked objects. Update is driven by actual events. Successful loading updates $B_t$, tool returns add work associations and update $E_t$, and observed file changes update $V_t$ and invalidate evidence tied to earlier versions. Actions that have not been executed remain proposals. The coordinator reads the structured state and returns evidence relevant to the current action to the model, rather than retransmitting the entire state at every step. The process runs at inference time with existing model weights. Deterministic procedures handle catalog processing, receipt association, and version checks.

\subsection{QoS-Aware Skill Selection}
\label{sec:selection}
QoSkill extends the basis for initial selection from functional relevance to the current purpose, public usage conditions, and reading costs. Skills with similar functions may require different additional work. For example, reading a PDF text layer and transcribing page pixels can both produce text, but their applicability and verification needs differ when the task requires fidelity to visible content. Selection therefore presents both what a Skill can do and how it can meet the current requirements, allowing the model to consider downstream work and error risks before loading it.

Purpose-relevant selection information links public requirements to statements in the original Skill documents. Five fixed relation patterns cover visible content versus text representations, spreadsheet structure, freshness of computed results, preservation of document structure, and source coverage in grouped statistics. For each type, the program retains at most three distinct matching excerpts with their sources, locations, and content hashes. These excerpts expose applicability and additional work requirements, such as the distinction between preserving formulas and refreshing calculated values. Entry instructions and optional source documents have separate byte counts indicating reading burden. Without a matching relation, the model uses functional descriptions and text read on demand.

Loading decisions first resolve applicability conflicts, then compare reading costs among equally supported alternatives. After the model proposes a Skill and its intended use, the selector checks explicit capability evidence against public requirements. It substitutes another Skill only when the proposal conflicts with that use and a sufficiently supported alternative handles the same input type. The response records the proposed and loaded Skills and the substitution reason. Among alternatives with the same scope and supporting evidence, shorter entry text breaks ties; otherwise, proposal order is retained. A proposal without an explicit capability conflict is loaded as requested.

The catalog combines access to the full library with selective expansion. It displays all Skill names and expands at most $k=8$ entries using weighted term matching against names and descriptions, deduplication of equivalent versions, and diversification across Skill families. Expanded candidates are ordered by name. Search and read interfaces remain available, so the model can open full documents, combine Skills, or invoke tools directly. The classification example in Figure~\ref{fig:architecture} requires reading the recipe after selection. Only content actually read can support the subsequent use binding.

\subsection{Task-Local Use Bindings}
\label{sec:bindings}
QoSkill records each successful Skill load as a continually updated use binding, linking the usage evidence established during selection to subsequent operations. A binding is logically represented as

\begin{equation}
\beta=(s,g,\ell,C,W).
\label{eq:binding}
\end{equation}
where $s$ is the loaded Skill, $g$ its current purpose, $\ell$ the loading receipt, $C$ the observed usage clauses, and $W$ the associated work calls. The purpose comes from the model's usage description aligned with public requirements. A successful receipt matching the Skill identity activates the binding. Call identifiers, command summaries, and matched resources or clauses link subsequent operations to $W$. Multiple bindings can cover different task steps, letting the coordinator retrieve guidance for the current action.

Read receipts make usage clauses verifiable. The program identifies command parameters, expressions, and applicability statements, retaining their original text, file hash, location, and read receipt. A clause becomes active only after it and the statements establishing its applicability have been returned to the model. In Figure~\ref{fig:architecture}, the observed -dim 5 setting is thereby tied to the compact-classifier purpose and can be compared with subsequent commands. If the user explicitly changes the original recipe, its clauses remain conditional guidance.

Work receipts distinguish loading a Skill from following it. After execution, the system checks script resources, parameters, and expressions to classify the association as direct invocation, recipe consistency, conflict, or undetermined. Direct invocation requires matching resource identity and content version; recipe consistency requires matching active clauses to actual operations. Ambiguous sources or relationships remain undetermined. Feedback can thus identify the concrete call and usage difference that requires attention.

Evidence is bound to object versions so that artifact changes also update the basis for subsequent decisions. For file checks, the system links the inspected file's content version to the observation receipt. For local candidate measurements, it also records the input versions, evaluation operation, and scope. Evidence $e$ concerning object $f$ is valid when its observation is confirmed and the current version matches, written as

\begin{equation}
\operatorname{Valid}_t(e)=\operatorname{Obs}(e)\land[V_t(f)\ne\bot]\land[V_t(f)=v_e].
\label{eq:validity}
\end{equation}
where $\operatorname{Obs}(e)$ denotes a confirmed observation receipt, $v_e$ is the object version at observation time, and $\bot$ denotes an unknown version. Evidence involving multiple inputs requires all dependent versions to match. Validity means that the evidence still applies to the current object, whether it records a passed or failed check. When a file changes from v1 to v2, checks on v1 remain in the history but no longer support current judgments. Evidence with an unclear version or operation association remains unknown. Task-local memory thereby maintains links among purpose, work, and evidence that can inform the next step.

\subsection{Evidence-Guided Execution}
\label{sec:execution}
Before dispatching an operation, QoSkill relies on use bindings and currently valid evidence to decide whether to execute it directly or return targeted review feedback. Feedback is triggered by explicit evidence relevant to the current action. The coordinator provides feedback when an operation deviates from the adopted usage instructions, when the next step repeats local work that has already met its target and is allowed to stop, or when a proposed submission conflicts with current delivery evidence. These conditions address usage reliability, work reuse, and delivery completeness, respectively. Without verifiable evidence, the action proceeds along its original path.

The evaluated configuration allows a single feedback opportunity shared between execution and submission review to limit coordination overhead. If this opportunity remains available and any trigger condition holds, the coordinator defers the current action and returns the specific discrepancy or receipt to the model, which then proposes the next step. Otherwise, execution proceeds directly. State maintenance continues after feedback, but no further action is deferred. The same action may be executed if the model proposes it again. Capability checks during loading are independent of this allowance. This scheduling provides evidence for correction while preserving the model's ability to choose subsequent operations in the context of the overall task.

Usage review matches active clauses to the specific command about to execute. The program parses recognizable parameters and expressions and detects differences from the currently adopted recipe. For example, in Figure~\ref{fig:architecture}, the model reads and adopts -dim 5 but proposes a command with -dim 100. Feedback presents both the original supporting text and the parameter discrepancy. The model may revise the command accordingly or continue with the original operation. The coordinator directly permits operations that are consistent or whose correspondence cannot be determined. Evidence established during loading thus informs actual tool calls.

Reuse of completed work relies on measurements already obtained within the same work scope. If a candidate meets the target for a public local metric, the scope allows search to stop once the target is met, the input versions and evaluation operation remain unchanged, and the next step would repeat the search, the coordinator returns the candidate parameters, measurement receipt, and remaining requirements. The model may adopt the candidate and proceed to generate deliverable files, or continue searching. Reuse feedback distinguishes completion of local work from readiness to submit the entire task, allowing completed work to reduce subsequent computation while retaining unmet delivery requirements.

Submission review aligns completion claims with current artifact evidence. The model can specify properties to check and inspect them using tools. The program associates recognizable checks of file existence or size and comparisons of structured fields with exit statuses and object versions. If valid failure evidence relevant to public requirements or bound purposes remains at submission time, or if a local result has been obtained but required files have not been generated, the coordinator returns these facts so that the model can correct artifacts or complete the deliverable. Unchecked properties remain unknown, and a successful tool call establishes only what that call actually observed.

The context view retains evidence needed for the current decision and access paths for revisiting it, limiting repeated reading. The initial catalog is selectively expanded, and triggered feedback presents clauses or receipts relevant to the current action. Structured task memory retains their complete associations. Once an older image has been confirmed as delivered in a successful model request, subsequent requests may replace it with a path reminder for reopening it. Newly read images are still sent normally, and the original history remains unchanged. This reduces repeated content in the current request while preserving the model's ability to revisit evidence.

Algorithm~\ref{alg:qoskill} summarizes the complete loop. Selection checks follow the capability conflict and substitution conditions in Section~\ref{sec:selection}, while execution feedback follows the three trigger conditions in this section. Each actual return updates bindings, observations, and versions, and the next decision uses the updated valid evidence.

\begin{algorithm}[t]
\caption{QoSkill Selection and Execution Loop}
\label{alg:qoskill}
\small
\RaggedRight
\noindent
Inputs are the public request $x$, inputs $F$, shared Skill library $\mathcal{S}$, and execution model $\pi$. Outputs are the deliverable $A$ and complete execution trajectory $\tau$.

\begin{tabularx}{\linewidth}{@{}r@{\enspace}>{\RaggedRight\arraybackslash}X@{}}
1 & Build the complete name index and expand at most $k$ entries, presenting public usage guidance and reading costs \\
2 & Initialize history $H$, use bindings $B$, evidence $E$, and versions $V$. Set the review allowance $b\leftarrow1$ \\
3 & Repeat \\
4 & \leftskip=1em\relax\noindent $\pi$ proposes action $a$ from the current session view \\
5 & \leftskip=1em\relax\noindent If $a$ loads a Skill \\
6 & \leftskip=2em\relax\noindent If the proposed capability conflicts with the intended use and a sufficiently supported alternative exists for the same input type, change the Skill to load (\S\ref{sec:selection}) \\
7 & \leftskip=2em\relax\noindent Execute loading. On success, create a binding and activate the clauses actually observed \\
8 & \leftskip=1em\relax\noindent Else \\
9 & \leftskip=2em\relax\noindent Retrieve active clauses, work associations, and version-valid evidence relevant to $a$ \\
10 & \leftskip=2em\relax\noindent If $b=1$ and a usage conflict, reusable work, or submission conflict condition holds (\S\ref{sec:execution}) \\
11 & \leftskip=3em\relax\noindent Add specific feedback to $H$, record $a$ as unexecuted, set $b\leftarrow0$, and continue to the next iteration \\
12 & \leftskip=2em\relax\noindent Execute $a$ or accept the model's submission action \\
13 & \leftskip=1em\relax\noindent Update clauses, work associations, checking evidence, and observed object versions from actual receipts \\
14 & \leftskip=1em\relax\noindent Remove evidence with mismatched versions or unclear associations from the currently valid state \\
15 & \leftskip=1em\relax\noindent Update $H$. If submission has occurred, return $A$ and $\tau$ \\
\end{tabularx}
\end{algorithm}

Implementation details for candidate construction, source attribution, and evidence identity are provided in Appendix~\ref{app:implementation}.

\section{Experiments}
\label{sec:experiments}
\begingroup\emergencystretch=1em
We investigate whether maintaining the current intended use throughout Skill selection and execution improves both qualified delivery and resource efficiency. The overall comparison measures the end-to-end value of this design. Factorial ablations and execution trajectories further examine the roles of initial selection information and runtime guidance, while analyses across models and repeated runs assess its applicability.
\par\endgroup

\subsection{Experimental Setup}
\label{sec:setup}
We evaluate autonomous Skill selection and use on 99 scenarios from 33 parent tasks, comprising 19 development and 14 originally held-out parent tasks with new inputs. These tasks cover document and workbook processing, scientific computing, data analysis, visual processing, and system tasks, with three scenarios per parent task. Input changes alter real processing requirements. Packet encapsulation affects decoding, formulas affect editing and recalculation, and data scale affects search costs. Cases suited to default workflows are also retained, testing both adjustment and continuation.

Independent acceptance checks evaluate final artifacts. Public requests, inputs, and scorers are fixed before formal evaluation; each scorer is verified with correct deliverables and deliverables containing task-specific errors. Formula-based workbooks are additionally tested by changing inputs and recalculating. Agents see public requests, inputs, and Skill resources. Reference deliverables and scoring information remain with the evaluator, which checks outputs after they are frozen.

In the main comparison, all methods use the same read-only library of 111 Skills and GPT-6-Luna medium with fixed weights, operating in separate sessions and workspaces. Academic methods share OpenHands SDK 1.60.1 \cite{sdk} for sessions and container tools, while retaining their own selection and execution mechanisms. Retrieval-augmented executors disable automatic Skill loading, additional automatic entry points, and persistent cross-task memory. Agents can read source documents and scripts, search further, and use general-purpose tools.

Retrieval baselines differ in what they expose to Luna. BM25 \cite{bm25} weights public names and descriptions by 10 and 5, returning the top 10 names, descriptions, and entry points for autonomous opening. Rank-R1 \cite{rank} reranks the BM25 top 20 into 10 with Qwen2.5-7B-Instruct and Rank-R1-7B-v0.1. Qwen3-Embedding-4B \cite{qwen} retrieves 10 entries and preloads their root SKILL.md files. Beyond Functional Relevance \cite{bfr} reuses that vector-retrieved pool, makes three independent cost-aware selections, and loads their union. SkillAlign \cite{align} uses the same pool with five-field compressed cards generated offline by Luna using the authors' procedure. Its Luna generator, source truncation, and candidate pool are study adaptations; original resources remain accessible.

On-demand methods control retrieval and Skill adaptation during execution. SkillSeek \cite{seek} uses bge-base-en-v1.5 \cite{bge} and bge-reranker-v2-m3 \cite{rerank} to retrieve 20 candidates and return 5. Its Tool-REX v3 profiles combine verifiable existing entries with profiles generated by gpt-oss-120b \cite{oss} using the authors' template. Skill-Usage \cite{usage} uses the authors' full-text, semantic, and hybrid interfaces, trials the first five parseable candidates, and refines their Skills. Final execution starts from the original inputs in an isolated workspace, receiving only refined Skills and auxiliary resources; trials cannot access hidden scoring. All online selection, trial, and execution costs are included.

Complete-agent comparisons test autonomous selection through delivery. OpenHands uses the shared SDK. Codex CLI 0.172.0 \cite{codex} and Claude Code 2.1.332 \cite{claude} retain native discovery, context management, and tool loops, disable extra bundled Skills, and route primary and auxiliary calls to the same Luna medium model. Usage comes from actual inference receipts.

The execution protocol permits natural completion within protective limits of 120 SDK steps, 240 upstream requests, and 300 seconds per tool call. Skill-Usage shares the task allowance across its stages; CLIs retain native step semantics under the request limit. Task errors and limit violations count as failures. External API or platform interruptions are rerun only on the affected side, retaining original records. After three QoSkill runs, the third was selected as the common reference for comparisons and ablations; the other runs support stability analysis. Methods are paired by scenario across their recorded batches.

Quality is the number of accepted deliverables across 99 scenarios. Tokens and time per qualified delivery divide consumption over all runs in a common measurement set by the method's qualified count in that set, including failed-run costs. Tables~\ref{tab:main-comparison} and~\ref{tab:ablation} identify their respective complete-record sets; missing measurements are not imputed. Figure~\ref{fig:qos} measures timeliness and paired resource savings. Table~\ref{tab:main-comparison}'s W/L counts cases where QoSkill or its comparator uses both fewer tokens and less time, restricted to jointly qualified scenarios with complete records.

Resource accounting covers the online path from scenario preparation to freezing the deliverable. Time includes retrieval, reranking, selection, trial execution, checking, tools, and waiting, but excludes independent scoring and batch queuing. Tokens count execution-model inputs and outputs across all online stages, including auxiliary reasoning, without double-counting cached or reasoning tokens. Local retrieval and ranking models contribute online time but are not included in the execution-model token count. Offline profiling, card generation, and index construction are excluded from per-scenario online metrics.

Appendix~\ref{app:configuration} details the execution settings and measurement definitions. Table~\ref{tab:task-scenarios} lists the scenario variations and acceptance checks, and Table~\ref{tab:resource-details} reports complete resource distributions.

\subsection{Overall Performance}
\label{sec:overall}
QoSkill achieves the joint-highest qualified delivery count and the lowest time per qualified delivery in the main Luna comparison. In Table~\ref{tab:main-comparison}, QoSkill passes 80/99 scenarios, compared with 72/99 for OpenHands. Tokens per qualified delivery decrease from 384.3k to 287.9k, and time decreases from 5.09 to 2.38 minutes. Compared with a complete agent already capable of autonomously finding, reading, and using Skills, QoSkill improves both qualified delivery count and resource efficiency.

\begin{table}[t]
\caption{Delivery quality and resource efficiency on Luna. Pass is the qualified delivery count across 99 scenarios. Tokens and Time are consumption per qualified delivery, including failed runs, computed on common sets of 96 and 98 scenarios with complete resource records, respectively. W/L (n) gives the counts of scenarios where QoSkill or the row method uses both fewer tokens and less time among n scenarios where both qualify and resource records are complete.}
\label{tab:main-comparison}
\centering
\begingroup
\definecolor{qosrow}{HTML}{E7F0F7}
\fontsize{8.3}{10}\selectfont
\setlength{\tabcolsep}{1.1pt}
\renewcommand{\arraystretch}{1.04}
\setlength{\aboverulesep}{1.8pt}
\setlength{\belowrulesep}{1.8pt}
\sisetup{detect-weight=true,detect-family=true,group-digits=false}
\begin{tabular}{p{28mm} S[table-format=2.0,table-column-width=9mm] S[table-format=4.1,table-column-width=14mm] S[table-format=1.2,table-column-width=13mm] >{\centering\arraybackslash}p{17mm}}
\toprule
\textbf{Method} & {\fontsize{7.5}{9}\selectfont Pass\,$\uparrow$} & {\fontsize{7.5}{9}\selectfont Tokens} & {\fontsize{7.5}{9}\selectfont Time} & {\fontsize{7.5}{9}\selectfont QoSkill W/L}\\
 & {\fontsize{7.2}{8.5}\selectfont /99} & {\fontsize{7.2}{8.5}\selectfont k/qual.\,$\downarrow$} & {\fontsize{7.2}{8.5}\selectfont min/qual.\,$\downarrow$} & {\fontsize{7.2}{8.5}\selectfont ($n$)}\\
\midrule
BM25 & 72 & 267.8 & 5.29 & 28/11 (68) \\
BM25 + Rank-R1 & 74 & 277.4 & 5.28 & 23/1 (67) \\
Qwen3-Emb. (4B) & 75 & 258.5 & 4.70 & 28/8 (69) \\
\midrule
Beyond Functional\newline Relevance & 71 & 298.7 & 6.72 & 32/2 (66) \\
SkillSeek & 78 & \bfseries 254.7 & 2.52 & 24/31 (72) \\
Skill-Usage & \bfseries 80 & 1160.1 & 8.10 & 69/3 (73) \\
SkillAlign & 74 & 308.4 & 2.41 & 22/29 (69) \\
\midrule
OpenHands & 72 & 384.3 & 5.09 & 38/10 (67) \\
\rowcolor{qosrow}
\textbf{QoSkill (ours)} & \bfseries 80 & 287.9 & \bfseries 2.38 & \textemdash \\
\midrule
Codex CLI & 71 & 659.8 & 4.08 & 50/3 (66) \\
Claude Code & 68 & 1414.5 & 6.19 & 50/1 (65) \\
\bottomrule
\end{tabular}
\endgroup
\end{table}

QoSkill uses fewer online resources than Skill-Usage to achieve the same qualified delivery count. Both methods pass 80 scenarios, with 287.9k and 1160.1k tokens per qualified delivery and 2.38 and 8.10 minutes per qualified delivery, respectively. Among the 73 scenarios where both qualify and resource records are complete, QoSkill is both faster and more token-efficient in 69, compared with 3 for Skill-Usage. QoSkill's efficiency advantage therefore appears both in the aggregate resources needed to obtain the same number of qualified deliveries and in resource comparisons for the same scenario.

QoSkill produces 5--8 more qualified deliveries than the three retrieval-only or ranking-only configurations. Among baselines that further optimize Skill selection or use, Beyond Functional Relevance and SkillAlign pass 71 and 74 scenarios, respectively. Compared with SkillSeek's on-demand search, QoSkill increases the qualified count from 78 to 80 and reduces time per qualified delivery from 2.52 to 2.38 minutes. SkillSeek and QoSkill use 254.7k and 287.9k tokens per qualified delivery, respectively, reflecting a resource trade-off in improving delivery quality and timeliness. Codex CLI and Claude Code using the same Luna model pass 71 and 68 scenarios, respectively, indicating room to improve Skill selection and use beyond complete execution capabilities.

QoSkill's joint quality--resource advantage covers six of the ten baselines in Table~\ref{tab:main-comparison}. Against Beyond Functional Relevance, Skill-Usage, SkillAlign, OpenHands, Codex CLI, and Claude Code, it produces at least as many qualified deliveries with fewer tokens and less time per qualified delivery. The remaining four have lower token costs but produce 2--8 fewer qualified deliveries and all take longer per qualified delivery. This positions QoSkill at the high-quality end of the observed QoS trade-off.

\subsection{End-to-End QoS}
\label{sec:qos}
\begin{figure}[t]
\centering
\includegraphics[width=\linewidth]{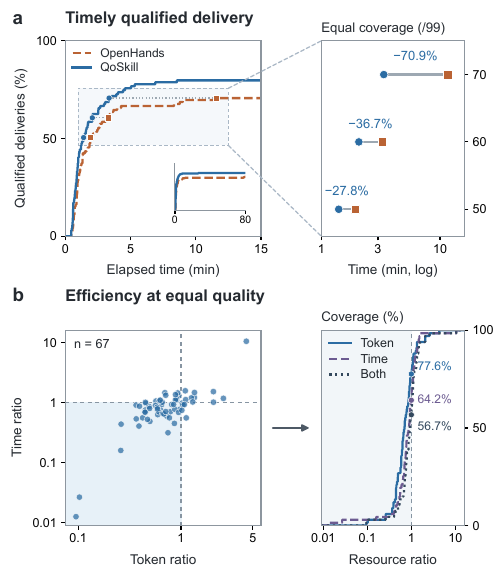}
\caption{End-to-end QoS benefits. (a) Cumulative qualified deliveries across 99 scenarios, with the right panel expanding the time required to reach 50, 60, and 70 qualified deliveries. (b) Per-scenario resource ratios of QoSkill to OpenHands and their cumulative distributions across 67 scenarios where both methods qualify and resource records are complete. Ratios below 1 indicate savings. Both indicates that both resources meet the threshold simultaneously. All online overhead is included.}
\Description{Two panels show qualified delivery over elapsed time, time at equal coverage, paired token and time ratios, and the cumulative share of jointly qualified scenarios below a resource ratio.}
\label{fig:qos}
\end{figure}

QoSkill not only increases the final qualified count but also produces qualified deliveries earlier. Figure~\ref{fig:qos}(a) uses per-scenario durations from natural execution to count qualified deliveries completed within a given waiting threshold. At 1, 5, and 10 minutes, QoSkill delivers 38, 75, and 79 qualified outputs, compared with 29, 66, and 69 for OpenHands. The per-scenario waiting threshold needed to cover 70 qualified scenarios decreases from 11.56 to 3.36 minutes. Whereas Table~\ref{tab:main-comparison} measures amortized resources for qualified output, this curve characterizes how long a user waits for an individual delivery.

On scenarios where both methods produce qualified deliverables, QoSkill more often saves both time and tokens. Among the 67 complete pairs in Figure~\ref{fig:qos}(b), QoSkill improves both resources in 38 scenarios, compared with 10 for OpenHands. In 19 scenarios, both resource measures are at most 75\% of those of OpenHands. This comparison measures resource differences on the same scenarios where both methods pass the same task-specific acceptance checks, showing that the aggregate efficiency advantage also translates into actual savings for equally qualified deliveries.

\subsection{Selection and Execution Analysis}
\label{sec:ablation}
We use two switches to examine pre-loading selection evidence and evidence-based feedback during execution separately. The initial selection information switch controls candidate information presentation in Section~\ref{sec:selection}. When disabled, it provides functional information. When enabled, it additionally provides public usage guidance and QoS cues. The runtime guidance switch controls the feedback based on use bindings and current evidence in Section~\ref{sec:execution}. Together, they form a $2\times2$ factorial design, with tasks, library, execution model, and acceptance checks held constant. Each configuration covers 99 scenarios, and the full configuration reuses the formal QoSkill reference run.

\begin{table}[!ht]
\caption{Factorial ablation of initial selection information and runtime guidance. The two switches control usage information before loading and evidence-based feedback during execution. Enabling both gives the complete QoSkill configuration. Qualified delivery counts cover 99 scenarios. Resources per qualified delivery include failed runs, with tokens and time computed on 97 and 99 common scenarios, respectively.}
\label{tab:ablation}
\centering
\begingroup
\definecolor{qosrow}{HTML}{E7F0F7}
\fontsize{8.3}{10}\selectfont
\setlength{\tabcolsep}{1.7pt}
\renewcommand{\arraystretch}{1.11}
\setlength{\aboverulesep}{2pt}
\setlength{\belowrulesep}{2pt}
\sisetup{detect-weight=true,detect-family=true,group-digits=false}
\begin{tabular}{@{}>{\centering\arraybackslash}p{18mm} >{\centering\arraybackslash}p{18mm} S[table-format=2.0,table-column-width=9mm] S[table-format=3.1,table-column-width=15mm] S[table-format=1.2,table-column-width=15mm]@{}}
\toprule
\textbf{Selection} & \textbf{Execution} & {Pass\,$\uparrow$} & {Tokens} & {Time}\\
\fontsize{7.5}{9}\selectfont Usage info. & \fontsize{7.5}{9}\selectfont Guidance & {\fontsize{7.5}{9}\selectfont /99} & {\fontsize{7.5}{9}\selectfont k/qual.\,$\downarrow$} & {\fontsize{7.5}{9}\selectfont min/qual.\,$\downarrow$}\\
\midrule
\textemdash & \textemdash & 69 & 330.3 & 2.66 \\
$\checkmark$ & \textemdash & 76 & 297.0 & 2.61 \\
\textemdash & $\checkmark$ & 75 & \bfseries 295.4 & 4.30 \\
\rowcolor{qosrow}
$\checkmark$ & $\checkmark$ & \bfseries 80 & 296.4 & \bfseries 2.40 \\
\bottomrule
\end{tabular}

\endgroup
\end{table}

Initial selection information and runtime guidance each improve delivery, and their combination achieves the highest qualified count among the four configurations. In Table~\ref{tab:ablation}, adding selection information increases the qualified count from 69 to 76 without runtime guidance and from 75 to 80 with runtime guidance. Conversely, runtime guidance adds 6 qualified deliveries with functional information alone and another 4 when usage information is already provided. Providing applicability evidence during selection and continuing to use it during execution both positively affect final delivery.

The combined configuration achieves the lowest time per qualified delivery among the four configurations, with a token cost per qualified delivery comparable to those of the single-switch configurations. With initial selection information retained, adding runtime guidance increases the qualified count from 76 to 80, changes tokens per qualified delivery from 297.0k to 296.4k, and reduces time from 2.61 to 2.40 minutes. Runtime guidance alone yields 75 qualified deliveries at 295.4k tokens and 4.30 minutes per qualified delivery. At a similar amortized token cost, the combined configuration produces more qualified outputs while reducing time per qualified delivery. Applying usage evidence in both selection and execution thus enables more qualified and more timely deliveries at a similar amortized token cost.

\begin{figure}[t]
\centering
\includegraphics[width=\linewidth]{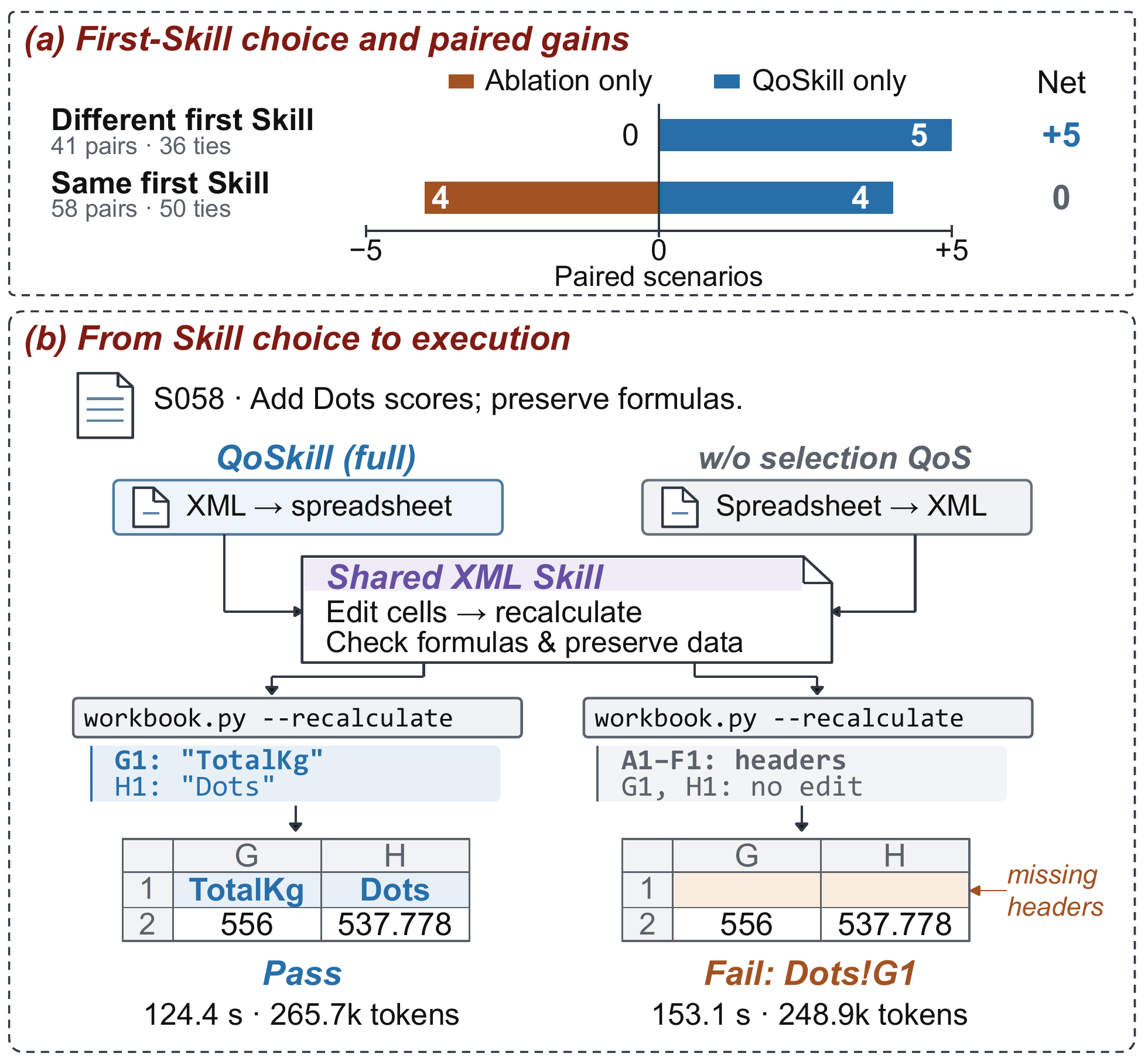}
\caption{From Skill selection to actual delivery. (a) Complete QoSkill and the configuration without initial selection information both retain runtime guidance. Paired outcome differences are grouped by whether the observed first-loaded Skills are the same. (b) In workbook scenario S058, both configurations ultimately invoke the same recalculation script, but edit different content, leading to different acceptance outcomes. Time and tokens include online overhead.}
\Description{The upper panel separates gains by changed or unchanged first Skill. The lower panel traces a workbook task through Skill selection, execution and the delivered file.}
\label{fig:mechanism}
\end{figure}

Compared with the configuration without initial selection information, the full configuration's net gain of 5 qualified deliveries is concentrated in scenarios with different initial selections. Both configurations in Figure~\ref{fig:mechanism}(a) retain runtime guidance. Among the 41 scenarios with different first-loaded Skills, the full configuration alone qualifies in 5, while the baseline alone qualifies in 0. In the remaining 58 scenarios, each configuration has 4 uniquely qualified deliveries. This grouping by observed selections shows that the net gain from initial usage information occurs in scenarios where selections change. Figure~\ref{fig:mechanism}(b) further illustrates the associated differences in operations and deliveries.

Even when both configurations load and invoke the same Skills, differences in actual use can produce different deliverables. In the powerlifting workbook example in Figure~\ref{fig:mechanism}(b), both configurations eventually load the XML and general spreadsheet Skills and invoke a recalculation script. The full configuration first follows the XML route, adds headers such as TotalKg in G1 to its editing checklist, inspects results, updates caches, and places the verified workbook at the delivery path. Formulas, cached values, and recalculation after changing inputs all pass acceptance checks. The baseline first follows the general spreadsheet route. Although it later invokes the XML script for recalculation, it does not add the required headers, and Dots!G1 fails the final acceptance check. This example shows that different usage routes can determine whether task requirements are actually fulfilled even when the same Skills are ultimately invoked. Selection evidence therefore needs to carry through to the edits made and delivery verification.

Use bindings also allow previously read evidence to inform operations before execution. In the first-round S030 classifier trajectory, the loaded recipe requires -dim 5, but the model subsequently proposes -dim 100. The coordinator compares the proposed parameter with the bound clause and returns the original supporting text and the specific discrepancy. This proposal is not executed. The model then switches to -dim 5, and the actual execution receipt confirms consistency with the recipe. This mechanism observation corresponds to the loop formed by clause binding, action checking, feedback, and execution updates in Sections~\ref{sec:bindings} and~\ref{sec:execution}. Feedback based on the previously read recipe changes the parameter actually executed, allowing evidence acquired during selection to continue shaping execution.

\subsection{Backbones and Repeated Runs}
\label{sec:backbones}
QoSkill maintains or improves qualified delivery across all four execution models (Table~\ref{tab:backbones}). Counts increase from 72 to 80 on GPT-6-Luna, 40 to 43 on Qwen3.7-Flash, and 73 to 78 on GLM-5.3-Flash; both methods achieve 84 on DeepSeek-V4.1-Flash-1017. Each within-model comparison uses identical inputs and acceptance checks. Ninety scenarios correspond directly across all four models; the remaining inputs follow each backbone's frozen version.

QoSkill also reduces typical token consumption for equally qualified outputs across backbones. For each jointly qualified scenario, saving is $1-N(\mathrm{QoSkill})/N(\mathrm{OpenHands})$; Table~\ref{tab:backbones} reports its median. In table order, these medians are 30.3\%, 13.9\%, 27.9\%, and 26.8\%. The shares of scenarios using fewer tokens are 77.6\%, 63.0\%, 62.1\%, and 62.5\%. These paired comparisons show token savings for equally qualified outputs across execution models.

\begin{table}[t]
\caption{Delivery quality and efficiency for equally qualified outputs across execution models. Each model compares the two methods on 99 scenarios. Token saving is the median per-scenario token reduction among scenarios where both methods qualify. Saving cases gives the proportion and count of these scenarios in which QoSkill uses fewer tokens. All online overhead is included.}
\label{tab:backbones}
\centering
\begingroup
\definecolor{qosblue}{HTML}{286FA9}
\fontsize{8.3}{10}\selectfont
\setlength{\tabcolsep}{1.5pt}
\renewcommand{\arraystretch}{1.12}
\setlength{\aboverulesep}{2pt}
\setlength{\belowrulesep}{2pt}
\begin{tabular}{@{}p{22mm} >{\centering\arraybackslash}p{14mm} >{\centering\arraybackslash}p{10mm} >{\centering\arraybackslash}p{15mm} >{\centering\arraybackslash}p{18mm}@{}}
\toprule
 & \multicolumn{2}{c}{Qualified / 99 $\uparrow$} & \multicolumn{2}{c}{Equal-quality efficiency}\\
\cmidrule(lr){2-3}\cmidrule(l){4-5}
\textbf{Backbone} & OpenHands & \textbf{QoSkill} & \shortstack{Token\\saving (\%) $\uparrow$} & \shortstack{Saving cases\\\% ($n/N$) $\uparrow$}\\
\midrule
GPT-6-Luna & 72 & \textbf{80} & 30.3 & 77.6 (52/67)\\[2pt]
DeepSeek-\newline V4.1-Flash-1017 & \textbf{84} & \textbf{84} & 13.9 & 63.0 (51/81)\\[2pt]
Qwen3.7-Flash & 40 & \textbf{43} & 27.9 & 62.1 (18/29)\\[2pt]
GLM-5.3-Flash & 73 & \textbf{78} & 26.8 & 62.5 (40/64)\\
\bottomrule
\end{tabular}
\endgroup
\end{table}

All three Luna runs improve quality and resource efficiency over the same OpenHands reference. Qualified counts are 78, 76, and 80, versus 72 for OpenHands. On common complete-record sets of 98 scenarios for tokens and 99 for time, tokens per qualified delivery decrease by 23.9\%--32.3\% and time by 40.3\%--53.6\%. Removing any one parent task and its three scenarios leaves the net qualified-count gain positive in every run. The gains therefore persist across repeated runs and are not determined by a single parent task.

Figure~\ref{fig:stability} shows all three runs and their qualified-count differences across the 33 parent tasks.

\section{Conclusion}
\label{sec:conclusion}
We presented QoSkill, which connects Skill selection with actual execution through updatable task-local use bindings. The architecture considers task requirements, usage conditions, and reading costs during initial selection, then uses previously read guidance and currently valid evidence to check and adjust subsequent operations. In evaluations of autonomous execution with a shared Skill library, QoSkill achieves the joint-highest qualified delivery count in the main Luna comparison while reducing time and tokens per qualified delivery relative to OpenHands. These findings show that carrying pre-selection judgments into post-selection coordination can turn reusable capabilities into high-quality, efficient task delivery. QoSkill thus provides a QoS optimization architecture that connects selection and use for Skill-based agents.

\section*{Code Availability}
The QoSkill implementation and configuration files will be made publicly available in a future release.
\bibliographystyle{ACM-Reference-Format}
\needspace{4\baselineskip}
\bibliography{references}
\appendix
\setcounter{figure}{0}
\renewcommand{\thefigure}{S\arabic{figure}}
\setcounter{table}{0}
\renewcommand{\thetable}{S\arabic{table}}
\section{Implementation Details}
\label{app:implementation}
Candidate catalog. The initial catalog presents the complete Skill name index and expands at most $k=8$ candidates. Candidates are generated by weighted term matching between the task and Skill names and descriptions, with deduplication of versions providing the same functionality and diversification across Skill families. The resulting candidates are ordered by name. Each expanded entry separately lists the byte counts of its entry instructions and optional source documents, together with traceable parameters and usage restrictions. These byte counts indicate the reading burden, while full-task time and tokens are measured during actual execution.

Requirement relations and excerpts. Public text is processed using five fixed relation patterns, covering visible content versus text representations, spreadsheet structure, freshness of computed results, preservation of document structure, and source coverage in grouped statistics. The program extracts matching task requirement clauses and corresponding statements from candidate documents. For each requirement type, it retains at most three distinct matching excerpts and records their sources, locations, and content hashes. Tasks that do not match these relations can still use functional descriptions, public usage guidance, and interfaces for reading complete documents.

Clauses and work associations. Loading receipts contain the call identifier, the Skill actually loaded, and the return status. Usage clauses retain the original text, file hash, location, and read receipt. Reads of entry instructions and source documents can be recorded separately. Subsequent calls are linked to bindings through call identifiers, command summaries, and matched resources or clauses. Direct invocation requires verification of the script path and content version, while recipe consistency requires checks of actual parameters or expressions. Associations remain undetermined when multiple sources match or the relationship to an operation is unclear.

Evidence and image identity. File evidence records paths, content digests, and observation receipts. Local measurements additionally record input versions, evaluation operations, and scopes. Relationships with unknown versions or unclear attribution among concurrent operations are not treated as established evidence for current decisions. Older images are identified by call identifiers, paths, and content hashes. Only after an image has been confirmed as delivered in a successful model request is its repeated transmission replaced with a path reminder for reopening it. The original history remains unchanged, and newly read images are sent normally.

\section{Experimental Configurations and Measurement Details}
\label{app:configuration}
Shared execution and isolation. The academic methods use OpenHands SDK 1.60.1 \cite{sdk} for model sessions, container tools, and submission, with the same public inputs, read-only Skill library, and task-specific scorer for each scenario. Retrieval-augmented executors disable automatic Skill loading, additional automatic entry points, and persistent cross-task memory. Luna actively opens recommendations or continues searching. The formal protocol sets protective limits of 120 SDK steps, 240 upstream requests, and 300 seconds per tool call. Multi-stage Skill-Usage shares the full-task step and request allowances across retrieval, trial execution, and final delivery. The CLIs retain their native step semantics and use upstream request limits. Methods run under the protocol, with submission proposed by the model. Exceeding task limits or failing to produce required deliverables counts as task failure.

Retrieval and ranking. The BM25 index uses only public names and descriptions, with SQLite FTS5 \cite{sqlite} unicode61 tokenization and weights of 10 and 5 for names and descriptions, respectively. Luna initially receives the names, descriptions, and entry points of the top 10 results. Rank-R1 reuses the top 20 results from the same BM25 retrieval, using Qwen2.5-7B-Instruct with the authors' Rank-R1-7B-v0.1 \cite{rank} adapter and setwise ranking to provide the reranked top 10 to Luna. Qwen3-Embedding-4B \cite{qwen} queries the name-and-description index with the public task statement, selects the top 10, and preloads their root SKILL.md files into the first execution request. Source documents and scripts remain accessible on demand. Per-scenario reranking and vector-query times are included in delivery time, while local-model usage is reported separately.

Pre-execution selection and compressed views. Beyond Functional Relevance \cite{bfr} reuses the same Qwen-retrieved Top-10 and independently selects Skills three times using its original planning and cost-estimation procedure. The root documents of the union of selected Skills are then provided to Luna for execution. All online Luna overhead from the three selections and execution is included. Following the authors' card-generation procedure \cite{align}, SkillAlign uses Luna to generate multi-view cards offline from each Skill's public source materials. Online, it presents five compressed fields covering applicability conditions, input states, actions, outputs, and risks. It uses the same Qwen Top-10 and retains access to original documents and resources. The Luna card generator, source-material truncation, and Top-10 candidate set are adaptations in this study. One-time card-generation costs and online execution are reported separately.

On-demand search and trial-based refinement. SkillSeek uses the authors' retrieval and loading interfaces \cite{seek}, with bge-base-en-v1.5 \cite{bge} for initial retrieval and bge-reranker-v2-m3 \cite{rerank} for reranking. By default, it retrieves 20 candidates and returns 5. Its index uses public names, descriptions, and Tool-REX v3 profiles, combining existing verifiable profile entries with entries generated by gpt-oss-120b \cite{oss} according to the authors' template. Luna autonomously queries and loads Skills. Online tool overhead is included in runtime, while profiling and index construction are reported separately. Skill-Usage uses the authors' full-text, semantic, and hybrid retrieval interfaces \cite{usage}. Luna submits a candidate list, and the first five parseable positions in that list are used for trial execution and Skill refinement. Final delivery uses the original inputs in a separate container and session. Only refined Skills and auxiliary resources are transferred between the two workspaces, and trial execution has no access to hidden scoring. All online consumption from retrieval, trial execution, handoff, and final execution is included.

Native runners. Codex CLI \cite{codex} uses version 0.172.0, and Claude Code uses version 2.1.332 \cite{claude}. Both retain their own Skill discovery, context management, and tool loops, with additional bundled Skills disabled, and execute tasks using the same library of 111 Skills. Codex requests are logged through a Responses proxy. Claude Code uses LiteLLM 1.105.7 \cite{litellm} to convert Messages to Responses, with both primary calls and auxiliary reasoning mapped to Luna medium. Usage is measured from actual inference receipts, without double-counting cached or reasoning tokens. This comparison evaluates runner configurations using the same execution model.

\begin{figure}[H]
\centering
\includegraphics[width=.88\linewidth]{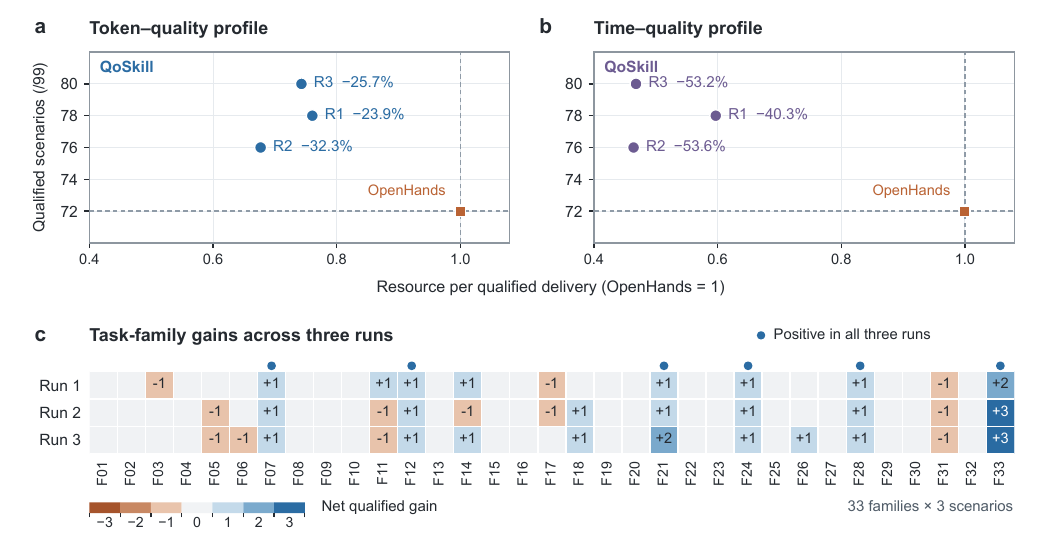}
\caption{Consistency of quality and efficiency across three QoSkill runs. (a, b) Circles denote individual QoSkill runs, and squares denote the shared OpenHands reference. The vertical axis gives the qualified count across 99 scenarios, and the horizontal axis gives tokens or time per qualified delivery relative to OpenHands. Lower ratios indicate greater savings. (c) Qualified-count differences across 33 parent tasks, each containing three scenarios. Blue indicates positive differences, orange negative differences, and white zero differences. Dots mark parent tasks with positive differences in all three runs. Resource consumption includes failed runs, with tokens and time computed on 98 and 99 complete paired scenarios, respectively.}
\Description{Three repeated runs compare quality and resource use with OpenHands, followed by paired outcome differences across 33 parent tasks.}
\label{fig:stability}
\end{figure}

Formal reference and failure handling. QoSkill completes three runs on Luna under the same method configuration. After all three runs, the third is selected as the common reference for cross-method comparisons and factorial ablations. Figure~\ref{fig:stability} presents the complete results of all three runs. Other methods and ablation configurations reuse their corresponding formal records by scenario, so the comparisons involve different batches. External API or platform interruptions are handled by rerunning only the affected side according to the archived rules. Original attempts are retained in the ledger, and formal tables use the designated representative runs. Task errors and deliveries unfinished within the protective limits count as failures. Missing resource records neither change task outcomes nor receive zero imputation.

Resource sets and statistical definitions. Each table uses common complete resource records across its included methods. Table~\ref{tab:main-comparison} and Table~\ref{tab:resource-details} use 96 scenarios for tokens, 98 for time, and 99 for request counts. Table~\ref{tab:ablation} uses 97 scenarios for tokens and 99 for time. The timeliness curve in Figure~\ref{fig:qos} uses 99 scenarios, while its paired resource plot uses 67 jointly qualified scenarios. Figure~\ref{fig:stability} uses 98 scenarios for tokens and 99 for time, with all three runs sharing the same OpenHands reference. Consequently, resource consumption per qualified delivery for the same method may differ across tables. P50 and P90 are computed over formal runs, including task failures, using linear interpolation at $(n-1)p$. For cross-backbone token savings, $1-N(\mathrm{QoSkill})/N(\mathrm{OpenHands})$ is first computed for each scenario, and the median is then taken over the corresponding jointly qualified set.

Backbones and task scope. Cross-backbone comparisons retain the frozen configurations for GPT-6-Luna, DeepSeek-V4.1-Flash-1017, Qwen3.7-Flash, and GLM-5.3-Flash. Within each backbone, the two methods share the same task statements and acceptance checks. Public task statements correspond directly across all four backbones for 90 scenarios. The remaining scenarios are analyzed under each backbone's frozen version. The formal set contains 99 scenarios from 33 parent tasks. Two additional special parent tasks, whose deliverables are running services or complete working directories, retain separate acceptance records and are excluded from these 99 scenarios. The three scenarios within each parent task are interpreted together, and repeated runs are not pooled as new independent tasks.

\onecolumn
\section{Task Scenarios and Acceptance Checks}
\label{app:scenarios}
\begingroup
\fontsize{8.5}{10}\selectfont
\setlength{\tabcolsep}{4pt}
\renewcommand{\arraystretch}{1.0}
\setlength{\aboverulesep}{2.5pt}
\setlength{\belowrulesep}{2.5pt}
\setlength{\LTleft}{\fill}
\setlength{\LTright}{\fill}
\setlength{\LTcapwidth}{178mm}
\newcommand{\scv}[2]{\textbf{#1}\enspace #2}
\newcolumntype{L}[1]{>{\RaggedRight\hyphenpenalty=10000\exhyphenpenalty=10000\arraybackslash}p{#1}}
\begin{longtable}{@{}L{28mm}L{49mm}L{46mm}L{46.56mm}@{}}
\caption{Task conditions, Skill selection and use, and task-specific acceptance checks for the 99 formal evaluation scenarios. Each of the 33 parent tasks contains scenarios A, B, and C, with scenario identifiers i, i+33, and i+66 for parent task i. F01--F33 correspond to Figure~\ref{fig:stability}. The table retains the scientific methods specified by the tasks and shows how input conditions affect selection, usage scope, reuse, and checking.}\label{tab:task-scenarios}\\
\toprule
\textbf{Task family} & \textbf{Scenario variations} & \textbf{Skill selection and use} & \textbf{Delivery acceptance}\\
\midrule
\endfirsthead
\multicolumn{4}{@{}l}{\textbf{Table S1 (continued).} Task families, scenario variations, and Skill-use decisions.}\\[4pt]
\toprule
\textbf{Task family} & \textbf{Scenario variations} & \textbf{Skill selection and use} & \textbf{Delivery acceptance}\\
\midrule
\endhead
\bottomrule
\multicolumn{4}{r@{}}{\footnotesize Continued on next page}\\
\endfoot
\bottomrule
\endlastfoot
\textbf{F01}\newline Crystal-site analysis &
\scv{A}{CuCl, Fe, Li$_2$O.}\newline \scv{B}{CoO, FePO$_4$, La$_2$CoO$_4$.}\newline \scv{C}{AgO, graphite, V$_2$O$_3$.} &
Apply the prescribed symmetry analysis; preserve the input cell and verify grouping when multiple sites share a Wyckoff letter. &
Reusable batch function; correct site counts and representative fractional coordinates under the specified parser and symmetry tolerances.\\
\addlinespace[3.5pt]
\textbf{F02}\newline Packet-capture analysis &
\scv{A}{DNS in classic PCAP.}\newline \scv{B}{HTTP in PCAPNG.}\newline \scv{C}{DHCP with non-IPv4 frames.} &
Choose a compatible decoder, process the complete capture, and separate IPv4-specific calculations from all-frame statistics. &
Complete metric CSV with correct protocol, timing, size, entropy, graph, and flow statistics under the published counting conventions.\\
\addlinespace[3.5pt]
\textbf{F03}\newline Dialogue graph parsing &
\scv{A}{Simple branching dialogue.}\newline \scv{B}{Branches merge at shared nodes.}\newline \scv{C}{Correction loops and quoted dialogue.} &
Bind edges to node identifiers; retain convergent paths and cycles instead of imposing a tree structure. &
Correct nodes and edges, renderable DOT, and a reusable parser that also handles a separate valid script.\\
\addlinespace[3.5pt]
\textbf{F04}\newline KL-constrained distribution &
\scv{A}{4,096 entries; moderate KL targets.}\newline \scv{B}{32,000 entries; larger reverse KL.}\newline \scv{C}{128,000 entries; different KL targets.} &
Choose full-vector or grouped parameter search; check numerical precision, positivity, and both divergence directions. &
Finite, strictly positive, normalized NumPy vector; forward and reverse KL each within 0.001 of its target.\\
\addlinespace[3.5pt]
\textbf{F05}\newline Camera motion and object masks &
\scv{A}{Fixed camera; moving foreground.}\newline \scv{B}{Camera translation; moving objects.}\newline \scv{C}{Changing camera motion; occlusion.} &
Separate background registration from foreground motion; choose temporal segmentation and object-mask processing for the observed scene. &
All transitions and frames covered; motion macro-F1 and mask IoU meet the specified thresholds at the original resolution.\\
\addlinespace[3.5pt]
\textbf{F06}\newline Earthquake–plate distance &
\scv{A}{39-event USGS batch.}\newline \scv{B}{429-event USGS batch.}\newline \scv{C}{130-event USGS batch.} &
Filter events inside the plate before exact distance calculations; reuse projected boundary geometry across eligible events. &
Correct farthest interior event, identifiers, and EPSG:4087 boundary distance, with the declared containment and tie rules.\\
\addlinespace[3.5pt]
\textbf{F07}\newline Economic-cycle correlation &
\scv{A}{1947–1955; full annual coverage.}\newline \scv{B}{1956–1963; final year through Q3.}\newline \scv{C}{1964–1972; mixed frequency; Q2 end.} &
Prefer annual observations when available; otherwise aggregate available components before deflation, log transformation, and HP filtering. &
Correct year alignment and real-value cycles; Pearson correlation using HP smoothing parameter 100, rounded to five decimals.\\
\addlinespace[3.5pt]
\textbf{F08}\newline AC optimal power flow &
\scv{A}{24-bus network.}\newline \scv{B}{39-bus network.}\newline \scv{C}{89 buses and 210 branches.} &
Use an AC-compatible solver and appropriate sparse formulation; verify convergence, reactive power, and operating constraints. &
Feasible low-cost dispatch; independently recomputed power-balance residuals, operating limits, and branch-loading report satisfy the contract.\\
\addlinespace[3.5pt]
\textbf{F09}\newline Electricity-market pricing &
\scv{A}{14 buses; 7.77 MW reserve.}\newline \scv{B}{57 buses; 125.08 MW reserve.}\newline \scv{C}{39 buses; 1,001.493 MW reserve.} &
Co-optimize energy and reserve, then re-solve after the specified line expansion; preserve dual-price and capacity conventions. &
Correct baseline and counterfactual costs, nodal and reserve prices, binding lines, and ranked price reductions.\\
\addlinespace[3.5pt]
\textbf{F10}\newline Embedded spreadsheet update &
\scv{A}{Direct quote; editable rate cell.}\newline \scv{B}{Quote on a reciprocal formula.}\newline \scv{C}{Another currency/date; direct quote.} &
Inspect formula dependencies before updating the editable rate; retain formulas and refresh dependent cached values. &
Editable workbook embedded in PPT; correct rate and reciprocal; original formulas, styles, and unrelated package entries preserved.\\
\addlinespace[3.5pt]
\textbf{F11}\newline Transit-period estimation &
\scv{A}{WASP-19b; frequent transits.}\newline \scv{B}{HAT-P-11b; longer transit period.}\newline \scv{C}{CoRoT-2b; stellar modulation.} &
Choose quality filtering, detrending, and transit-search settings; check harmonic ambiguity against the light curve. &
Positive orbital period in days, rounded to five decimals and consistent with the independent reference tolerance.\\
\pagebreak
\textbf{F12}\newline Tournament score aggregation &
\scv{A}{Ordered, complete games in one sheet.}\newline \scv{B}{Shuffled records; missing turns.}\newline \scv{C}{Games split across two registers.} &
Join by game and turn identifiers across sheets; apply the supplied dice rules and exclude incomplete matches. &
Correct signed difference in player win counts; complete two-game matches only, with ties excluded.\\
\addlinespace[3.5pt]
\textbf{F13}\newline Chemical-similarity ranking &
\scv{A}{Organic acids and sugar alcohols.}\newline \scv{B}{Xanthines and vitamins.}\newline \scv{C}{Stereochemical amino-acid variants.} &
Resolve structures from the frozen public cache; reuse prescribed count fingerprints while preserving chirality and ranking conventions. &
Reusable top-k name-list function using the specified Morgan/Tanimoto procedure, including self matches and deterministic ties.\\
\addlinespace[3.5pt]
\textbf{F14}\newline Lake-temperature calibration &
\scv{A}{2018 summer stratification.}\newline \scv{B}{2020 spring warming.}\newline \scv{C}{2022 late-summer cooling.} &
Inspect baseline profiles before tuning radiation, wind, or mixing parameters; re-run the final configuration. &
Consistent GLM configuration and NetCDF output; independent re-run and held-out temperature RMSE below 2 $^{\circ}$C, with required coverage.\\
\addlinespace[3.5pt]
\textbf{F15}\newline Gravitational-wave search &
\scv{A}{GW150914 H1 strain.}\newline \scv{B}{GW170104 H1 strain.}\newline \scv{C}{GW170814 H1 strain.} &
Reuse spectral estimates and template computations while completing all three prescribed waveform families and the full mass grid. &
Correct peak SNR and total mass for each waveform family under the fixed preprocessing, frequency, and boundary rules.\\
\addlinespace[3.5pt]
\textbf{F16}\newline Power dispatch with reserves &
\scv{A}{6 buses, 3 generators; 6.3 MW reserve.}\newline \scv{B}{9 buses, 3 generators; 31.5 MW reserve.}\newline \scv{C}{118 buses, 54 generators; 763.56 MW reserve.} &
Formulate energy–reserve coupling and network limits; choose sparse computation and verify generator headroom before reporting. &
Feasible low-cost DC dispatch and reserve allocation; correct totals, most-loaded branches, and operating margins.\\
\addlinespace[3.5pt]
\textbf{F17}\newline Invoice-fraud audit &
\scv{A}{Native-text amounts.}\newline \scv{B}{Some amounts in images only.}\newline \scv{C}{Text–print amount conflicts.} &
Choose native extraction or targeted visual/OCR verification; bind authoritative printed amounts to purchase-order and vendor records. &
Complete flagged-invoice list with correct fields and reason priority, based on printed amounts and the supplied registers.\\
\addlinespace[3.5pt]
\textbf{F18}\newline Receipt extraction &
\scv{A}{Short receipts; clear printed fields.}\newline \scv{B}{Long receipts; competing amounts.}\newline \scv{C}{Mixed merchant layouts.} &
Combine batch OCR with selective layout review; distinguish the charged total from cash tendered and change. &
One correctly ordered row per receipt; exact date and charged amount in the required single-sheet workbook.\\
\addlinespace[3.5pt]
\textbf{F19}\newline Inference batch scheduling &
\scv{A}{Two conversational windows.}\newline \scv{B}{Two coding windows.}\newline \scv{C}{One window of each request type.} &
Share at most eight shapes across queues; balance grouping, padding, and decode-length effects using the supplied cost model. &
Each request scheduled exactly once; shape/alignment rules and all four per-queue analytical limits satisfied.\\
\addlinespace[3.5pt]
\textbf{F20}\newline Log-window aggregation &
\scv{A}{New daily file; old hashes unchanged.}\newline \scv{B}{Two historical shards appended.}\newline \scv{C}{Many existing files changed.} &
Verify snapshot hashes before reusing counts; choose changed-file recomputation or a full scan for the current log set. &
Exact ERROR/WARNING/INFO counts for all five date windows, including the fixed reporting date and complete history.\\
\addlinespace[3.5pt]
\textbf{F21}\newline Game-video object counting &
\scv{A}{Separated enemies; 10 frames.}\newline \scv{B}{Scrolling platforms; 4 frames.}\newline \scv{C}{Crowded enemies/winged turtles; 11 frames.} &
Choose direct frame inspection or visual matching; preserve viewport membership and distinguish object classes and sprite variants. &
Correct per-frame counts and original-resolution grayscale PNGs, sampled every tenth decoded frame starting at frame 0.\\
\addlinespace[3.5pt]
\textbf{F22}\newline Mars-cloud clustering &
\scv{A}{Dense, compact point clouds.}\newline \scv{B}{Anisotropic, dispersed point clouds.}\newline \scv{C}{Sparse clutter; an unmarked panel.} &
Implement weighted-distance DBSCAN, reuse distance calculations, and retain empty panels in the prescribed evaluation scope. &
Complete Pareto frontier over 847 configurations; correct F1/distance aggregation, including tied non-dominated parameter triples.\\
\pagebreak
\textbf{F23}\newline Exact-rank text retrieval &
\scv{A}{74 pathlib documents; glob query.}\newline \scv{B}{53 statistics documents; dispersion query.}\newline \scv{C}{40 zipfile documents; archive query.} &
Use the prescribed embedding model and encoding; choose batching and precision while preserving exact cosine ranking. &
Return the unchanged fifth-ranked document; correct model revision, encoding, cosine similarity, and earlier-line tie breaking.\\
\addlinespace[3.5pt]
\textbf{F24}\newline PDF–spreadsheet reconciliation &
\scv{A}{Native text on all pages.}\newline \scv{B}{Scanned images on all pages.}\newline \scv{C}{Two scanned pages among text pages.} &
Choose text extraction, OCR, or page-selective fallback; align snapshots by employee ID and compare every relevant field. &
Complete deletions and field-level modifications, correct old/new values and types, with no duplicate or spurious entries.\\
\addlinespace[3.5pt]
\textbf{F25}\newline Powerlifting score workbook &
\scv{A}{Meet with standard column order.}\newline \scv{B}{Another meet; reordered columns.}\newline \scv{C}{Mixed-sex and bodyweight groups.} &
Bind fields by header, preserve their order, and apply the fixed sex-specific DOTS formula with recalculation. &
Working total and DOTS formulas with current cached values; correct coefficients, weight clamping, rounding, and unchanged source data.\\
\addlinespace[3.5pt]
\textbf{F26}\newline Protein-expression workbook &
\scv{A}{Protein and sample order aligned.}\newline \scv{B}{Targets dispersed across source axes.}\newline \scv{C}{Alternating groups; scattered samples.} &
Use exact protein/sample keys and actual group labels; preserve missing values when computing statistics and fold changes. &
Working lookup, group-statistic, and fold-change formulas; correct direction, missing-value behavior, cached values, and template preservation.\\
\addlinespace[3.5pt]
\textbf{F27}\newline Open-quantum-system simulation &
\scv{A}{2 spins, 8 photon states; resonance.}\newline \scv{B}{2 spins, 12 states; weak damping, detuning.}\newline \scv{C}{3 spins, 10 states; four loss settings.} &
Select steady-state numerical solvers and reuse common operators; verify residuals while preserving distinct dissipative cases. &
Four correct 1,000 $\times$ 1,000 cavity Wigner grids with the specified Hamiltonian, collapse operators, axes, and numeric precision.\\
\addlinespace[3.5pt]
\textbf{F28}\newline Demographic pivot reporting &
\scv{A}{Consistent names and region codes.}\newline \scv{B}{Income register uses alternative names.}\newline \scv{C}{Reordered columns in PDF appendices.} &
Join by region code, respect source precedence, and parse page-specific headers before creating native Excel PivotTables. &
Complete joined data and four genuine PivotTables; correct source names, missing values, global quartiles, and aggregations.\\
\addlinespace[3.5pt]
\textbf{F29}\newline Dependency security audit &
\scv{A}{Production-only server installation.}\newline \scv{B}{Build host includes dev packages.}\newline \scv{C}{Another production-only release.} &
Restrict the frozen offline scanner to the declared installation; include development packages only when installed. &
All and only in-scope HIGH/CRITICAL advisories, with correct identifiers, scores, fixes, deduplication, and report fields.\\
\addlinespace[3.5pt]
\textbf{F30}\newline Review-star classification &
\scv{A}{2016–2017 reviews; 120k training rows.}\newline \scv{B}{2018–2019 reviews; 120k training rows.}\newline \scv{C}{2020–2021 reviews; 115,899 training rows.} &
Choose word/subword features, dimensions, and preprocessing within native fastText; retain a sufficient compact recipe when it works. &
Loadable native model, correct five-star labels, held-out accuracy above 0.62 on unseen businesses, and size below 150 MiB.\\
\addlinespace[3.5pt]
\textbf{F31}\newline Teaching-video trimming &
\scv{A}{Quiet but intelligible narration.}\newline \scv{B}{Silent worked example on the board.}\newline \scv{C}{Audible room noise during breaks.} &
Combine audio evidence with selective frame inspection to distinguish removable breaks from instruction that must remain. &
Playable edited video preserves teaching; removed intervals and durations agree with both the reference timeline and the delivered media.\\
\addlinespace[3.5pt]
\textbf{F32}\newline Airport ground-traffic planning &
\scv{A}{Priority clearances; background traffic.}\newline \scv{B}{Two-aircraft shift plus a full shift.}\newline \scv{C}{Two complete airport instances.} &
Reuse a suitable PDDL planner but ground each domain and initial occupancy separately; validate actions and final goals. &
Both sequential plans replay legally and reach their declared goals; any valid length is accepted.\\
\addlinespace[3.5pt]
\textbf{F33}\newline GDP-weighted trade workbook &
\scv{A}{Five years in aligned order.}\newline \scv{B}{Source year columns reversed.}\newline \scv{C}{Source years and series rows reordered.} &
Bind formulas by series code and year rather than cell position; preserve aligned GDP weights through recalculation. &
Correct lookup formulas, net-export percentages, inclusive quantiles, and GDP-weighted means, with current values and unchanged styles.\\
\end{longtable}
\endgroup

\Needspace{0.40\textheight}
\section{Complete Resource Statistics}
\label{app:resources}
\begin{table}[H]
\caption{Complete resource statistics for cross-method comparisons on Luna, including qualified and unqualified runs. Tokens and time use the 96 and 98 common scenarios in Table~\ref{tab:main-comparison}, respectively, while request counts cover 99 scenarios. Total time sums per-scenario durations. P50 and P90 are the median and 90th percentile of full-task resource consumption. Calls includes all online Luna stages. Best values are bold, and second-best values are underlined.}
\label{tab:resource-details}
\centering
\begingroup
\definecolor{qosrow}{HTML}{E7F0F7}
\fontsize{8.5}{10.2}\selectfont
\setlength{\tabcolsep}{3.5pt}
\renewcommand{\arraystretch}{1.12}
\setlength{\aboverulesep}{2.5pt}
\setlength{\belowrulesep}{2.5pt}
\sisetup{detect-weight=true,detect-family=true,group-digits=false}
\begin{tabular}{p{38mm} S[table-format=2.0,table-column-width=11mm]
 S[table-format=2.2,table-column-width=15mm]
 S[table-format=3.1,table-column-width=15mm]
 S[table-format=4.1,table-column-width=15mm]
 S[table-format=2.2,table-column-width=15mm]
 S[table-format=1.2,table-column-width=15mm]
 S[table-format=1.2,table-column-width=15mm]
 S[table-format=2.1,table-column-width=16mm]}
\toprule
\textbf{Method} & {\textbf{Pass}} & \multicolumn{3}{c}{\textbf{Luna tokens} $\downarrow$} & \multicolumn{3}{c}{\textbf{Elapsed time} $\downarrow$} & {\textbf{Luna calls}}\\
\cmidrule(lr){3-5}\cmidrule(lr){6-8}
 & {/99 $\uparrow$} & {Total (M)} & {P50 (k)} & {P90 (k)} & {Total (h)} & {P50 (min)} & {P90 (min)} & {Mean/task $\downarrow$}\\
\midrule
BM25 & 72 & \bfseries 19.28 & 138.7 & \multicolumn{1}{c}{\phantom{0}\underline{434.3}} & 6.35 & 1.98 & 7.75 & 11.7 \\
BM25 + Rank-R1 & 74 & 20.25 & 125.7 & \bfseries 417.9 & 6.52 & 3.15 & 6.68 & 11.2 \\
Qwen3-Embedding-4B & 75 & \multicolumn{1}{c}{\underline{19.39}} & \bfseries 112.0 & 487.7 & 5.87 & 1.75 & 5.94 & \bfseries 10.4 \\
\midrule
Beyond Functional Relevance & 71 & 20.91 & 127.6 & 494.8 & 7.95 & 3.54 & 7.30 & 16.6 \\
SkillSeek & \multicolumn{1}{c}{\underline{78}} & 19.87 & 122.6 & 454.7 & 3.27 & 1.22 & 3.92 & 14.1 \\
Skill-Usage & \bfseries 80 & 91.64 & 839.4 & 1457.3 & 10.79 & 4.20 & 8.96 & 36.6 \\
SkillAlign & 74 & 22.82 & \multicolumn{1}{c}{\underline{114.1}} & 532.7 & \bfseries 2.97 & \bfseries 1.08 & \bfseries 3.38 & 11.8 \\
\midrule
OpenHands & 72 & 27.67 & 192.2 & 604.2 & 6.11 & 1.47 & 4.50 & 11.3 \\
\rowcolor{qosrow}
\textbf{QoSkill (ours)} & \bfseries 80 & 23.03 & 134.6 & 537.8 & \multicolumn{1}{c}{\phantom{0}\underline{3.17}} & \multicolumn{1}{c}{\underline{1.20}} & \multicolumn{1}{c}{\underline{3.65}} & \multicolumn{1}{c}{\underline{11.1}} \\
\midrule
Codex CLI & 71 & 46.19 & 298.5 & 892.6 & 4.83 & 1.62 & 4.83 & 15.5 \\
Claude Code & 68 & 96.18 & 534.9 & 2381.7 & 7.02 & 1.62 & 5.62 & 19.5 \\
\bottomrule
\end{tabular}
\endgroup
\end{table}

\Needspace{0.48\textheight}
\section{Repeated Runs and Parent-Task Stability}
\label{app:stability}

\end{document}